\documentclass[aps,prl,reprint,superscriptaddress,longbibliography,floatfix]{revtex4-2}
\usepackage{amsmath,amssymb}
\usepackage{graphicx}
\usepackage{xcolor}

\usepackage[colorlinks=true,citecolor=blue,linkcolor=blue,urlcolor=blue]{hyperref}

\newcounter{algorithm}

\newenvironment{duoalgorithm}[1]{%
  \par\medskip\noindent\begin{minipage}{\linewidth}
  \small\hrule\smallskip
  \refstepcounter{algorithm}%
  \textbf{Algorithm~\thealgorithm.}\quad #1\par
  \smallskip\hrule\medskip
}{\par\medskip\hrule\end{minipage}\par}
\makeatletter
\newenvironment{duotable}{%
  \par\noindent\begin{minipage}{\linewidth}
  \def\@captype{table}\small
}{\end{minipage}\par}
\makeatother

\begin{document}

\title{Dual-branch Neural Quantum States}

\author{Wenli Duan}
\thanks{These authors contributed equally to this work.}
\affiliation{Institute of Fundamental and Frontier Sciences, University of Electronic Science and Technology of China, Chengdu 611731, China}

\author{Lu Zhong}
\thanks{These authors contributed equally to this work.}
\affiliation{Institute of Fundamental and Frontier Sciences, University of Electronic Science and Technology of China, Chengdu 611731, China}

\author{Lei Wang}
\email[Contact author: ]{wanglei@iphy.ac.cn}
\affiliation{Beijing National Laboratory for Condensed Matter Physics and Institute of Physics, Chinese Academy of Sciences, Beijing 100190, China}

\author{Pan Zhang}
\email[Contact author: ]{panzhang@itp.ac.cn}
\affiliation{Institute of Theoretical Physics, Chinese Academy of Sciences, Beijing 100190, China}
\affiliation{School of Fundamental Physics and Mathematical Sciences, Hangzhou Institute for Advanced Study, UCAS, Hangzhou 310024, China}

\author{Ying Tang}
\email[Contact author: ]{jamestang23@gmail.com}
\affiliation{Institute of Fundamental and Frontier Sciences, University of Electronic Science and Technology of China, Chengdu 611731, China}
\affiliation{School of Physics, University of Electronic Science and Technology of China, Chengdu 611731, China}
\affiliation{Key Laboratory of Quantum Physics and Photonic Quantum Information, Ministry of Education, University of Electronic Science and Technology of China, Chengdu 611731, China}
\affiliation{Non-classical Information Science Basic Discipline Research Center of Sichuan Province, University of Electronic Science and Technology of China, Chengdu 611731, China}

\begin{abstract}
Neural quantum states (NQS) provide a powerful framework for quantum many-body systems. 
Conventional NQS naturally incorporate physical symmetries but rely on costly Markov chain Monte Carlo sampling, whereas autoregressive models allow efficient ancestral sampling but face a fundamental tension between sequential generation and physical symmetries.
Here, we introduce DuoNQS, a new framework %
that reconciles these two as dual branches of a single network, serving as both a symmetry-preserving wave function and an autoregressive sampler.
This unification enables highly efficient ancestral sampling without sacrificing accuracy. 
For the spin-$1/2$ square-lattice $J_1$-$J_2$ Heisenberg model on periodic lattices at $J_2/J_1=0.5$, DuoNQS can simulate $20\times20$ sites on a single GPU and reach at least a 14.77-fold %
speedup over the best baseline per variational step.
Finite-size scaling shows suppressed magnetic and valence-bond orders with an algebraic decay of spin correlations, implying a gapless quantum spin liquid.
Through symmetry-preserving autoregressive modeling, DuoNQS opens new avenues for exploring large-scale quantum many-body systems.
\end{abstract}
\maketitle

\textit{Introduction.---}
Neural quantum states (NQS) offer a powerful variational framework for quantum many-body systems by compactly representing wave functions in exponentially large Hilbert spaces~\cite{Carleo2017,Choo2019,Lange2024,Wu2024Benchmarks}.
Recent advances in neural network architectures and variational optimization have extended their applicability to a wide range of physical systems, including frustrated quantum magnets~\cite{Viteritti2026,Fan2026,Rende2026Scaling} and the Hubbard model~\cite{Sharma2026,Gu2026}.
A key ingredient in the success of NQS across these systems is the incorporation of Hamiltonian symmetries, which concentrate the variational search on a physically relevant sector of the Hilbert space~\cite{Choo2018Symmetries,Reh2023}.
Combined with Markov chain Monte Carlo (MCMC) sampling and variational optimization, symmetry-preserving NQS have achieved high accuracy for frustrated quantum systems~\cite{Roth2023,Viteritti2023,Chen2024}. 
Yet the computational cost of MCMC sampling can become a major bottleneck~\cite{Bagrov2021} in large-scale simulations~\cite{Gu2026}, posing a fundamental challenge to studying increasingly large and strongly correlated systems.

Autoregressive (AR) models, widely used in generative artificial intelligence especially modern language modeling~\cite{Oord2016PixelRNN,Brown2020GPT3,Hoffmann2022Chinchilla}, offer an attractive alternative.
By factorizing a joint probability distribution into a sequence of conditional probabilities, these models can both evaluate the probability of a given configuration and draw samples directly from the model distribution~\cite{Wu2019VAN,Sharir2020}. This capability has inspired the development of AR neural quantum states, in which the representation and sampling of a many-body wave function are unified~\cite{Sharir2020,HibatAllah2020,Moss2025,FastNQS2027}. The sampling advantage, however, comes at the cost of reduced variational flexibility and accuracy~\cite{Bortone2024}, and incompatibility with the physical symmetries of the system.

Reconciling AR generation with the global symmetries of quantum many-body systems, remains particularly challenging. A periodic lattice possesses no preferred origin or direction, yet sequential generation imposes a prescribed ordering. A deeper difficulty arises from the quantum nature of symmetry projection. Although certain conservation laws can be enforced sequentially~\cite{HibatAllahSymm2022,Malyshev2023,Humeniuk2023,Luo2023}, coherent projection onto a spatial symmetry sector involves interference among the amplitudes of symmetry related configurations~\cite{Reh2023,Bortone2024}. Accounting for this interference during sample generation generally requires summing over spins that have yet to be generated. 
Can spins be generated sequentially while preserving the physical symmetries of the quantum state?

\begin{figure*}[!t]
\centering
\includegraphics[width=\textwidth]{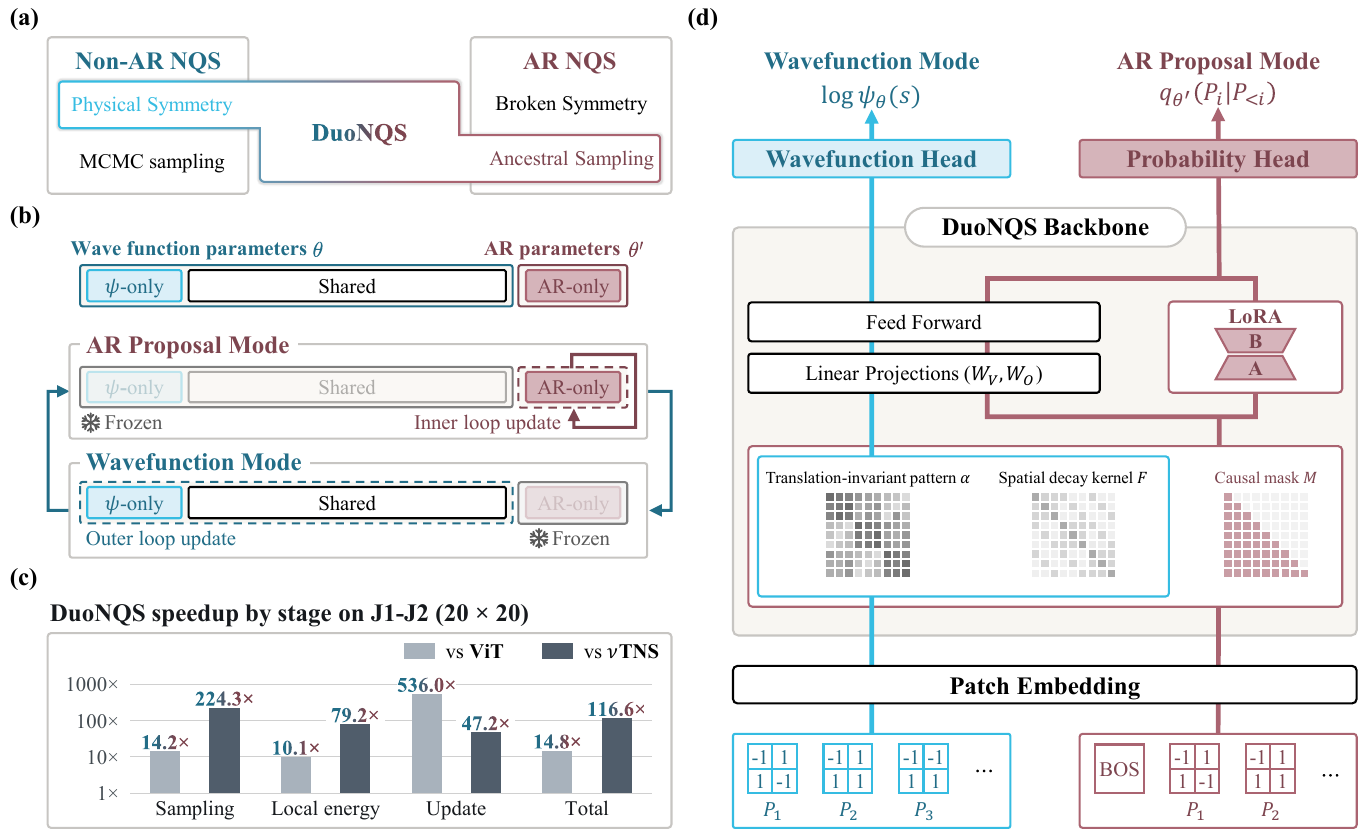}
\caption{\label{fig:architecture}
DuoNQS reconciles physical symmetry and ancestral sampling within a single neural network.
(a) Non-autoregressive NQS typically rely on MCMC sampling.
DuoNQS preserves physical symmetries through projection while drawing independent configurations from an autoregressive (AR) proposal.
(b) Both modes share a backbone, with few additional parameters $\theta'$ for the AR proposal.
The inner loop adapts $\theta'$ at fixed $\theta$, while the outer loop updates $\theta$ at fixed $\theta'$.
(c) On $20\times20$ $J_1$-$J_2$ Heisenberg model, DuoNQS achieves $14.8\times$ and $116.6\times$ speedups per VMC step over ViT and $\nu$TNS, respectively, on a single NVIDIA H100.
(d) Shared components are in black.
The wavefunction mode (blue) evaluates $\log\psi_\theta(s)$ using all patches.
In AR proposal mode (burgundy), a causal mask $M$ with low-rank adapters (LoRA) enable the same network to get $q_{\theta'}(P_i\mid P_{<i})$ from preceding patches. 
The corresponding attention matrices are $\alpha\odot F$ and $\alpha\odot F\odot M$, with  
element-wise multiplication $\odot$.}
\end{figure*}

In this Letter, we introduce DuoNQS, a framework that reconciles AR generation and global physical symmetry within a single neural network. The key insight is that the order in which spins are generated need not constrain the symmetry of the quantum state. 
Through a shared backbone, DuoNQS represents a symmetry-preserving wave function and leverages the learned many-body correlations to generate independent AR proposals.
Importance sampling bridges the mismatch between the proposal and Born distributions~\cite{Nicoli2019,Ledinauskas2025}.
We apply DuoNQS to the spin-$1/2$ square-lattice $J_1$-$J_2$ Heisenberg model at $J_2/J_1=0.5$, where the nature of the ground state remains under debate~\cite{Hu2013,Nomura2021,Liu2022,Qian2024}. DuoNQS enables simulations of periodic lattices with $20\times20$ sites on a single GPU, achieving a variational energy within $0.06\%$ of the CNN-MPS~\cite{Fan2026}, %
while delivering a 117-fold speedup per variational Monte Carlo (VMC) step. %
Exploiting this scalability, we examine the competing orders through finite-size scaling and observe an apparent algebraic decay of staggered spin correlations. With the suppression of N\'eel, dimer, and plaquette orders, these findings are consistent with a gapless quantum spin liquid.

\textit{DuoNQS.---}
Conventional AR neural quantum states face two competing requirements: the variational wave function should capture the global symmetries of the target state, and its Born distribution needs to support efficient ancestral sampling along a prescribed ordering~\cite{Sharir2020,HibatAllah2020}. DuoNQS reconciles these requirements by decoupling wave function representation from  ancestral sampling [Fig.~\ref{fig:architecture}(a)].

For a configuration $s$ partitioned into patches $P_i$, the target Born distribution and the proposal take the form
\begin{equation}
 \begin{aligned}
 p_\theta(s) &= |\Psi_\theta(s)|^2 / Z_\theta, \\
 q_{\theta'}(s;\theta) &= \prod_i q_{\theta'}(P_i \mid P_{<i}; \theta),
 \end{aligned}
 \label{eq:born_proposal}
\end{equation}
where $Z_\theta = \sum_s |\Psi_\theta(s)|^2$.
Separating the target and proposal distributions lifts the conventional AR-NQS constraint that the Born distribution itself factorize causally. 
Causality acts only on $q_{\theta'}$, giving broad flexibility in choosing $\Psi_\theta$ as any architecture that evaluates amplitudes on complete configurations.

Spin correlations learned during energy minimization may also help predict the next patch.
We therefore adapt the same network to process both complete and partially generated configurations.
Here we implement DuoNQS with a vision transformer (ViT) operating in two modes [Fig.~\ref{fig:architecture}(d)].
The proposal uses a subset of the wave function parameters $\theta$ together with its own parameters ${\theta'}$.

In wavefunction mode, each patch couples to all others through a learned function of their relative displacement~\cite{Rende2024Linear,Viteritti2026}.
The network sums the final patch features and maps the sum to the complex log amplitude $\log\psi_\theta(s)$.
The resulting amplitude is invariant under lattice translations that preserve the patch partition.
Our target state $\Psi_\theta$ is $\psi_\theta$ during initial training and its symmetry projection during fine-tuning~\cite{SM}.

In proposal mode, a causal mask restricts the prediction of $P_i$ to the preceding patches $P_{<i}$.
We exclude patch configurations incompatible with the prescribed total magnetization.
Since the shared weights are optimized for noncausal attention, we introduce trainable corrections to selected weight matrices $W_\theta$. We implement these corrections using low-rank adapters (LoRA)~\cite{Hu2022}, for parameter efficiency,
\begin{equation}
 W_{\mathrm{prop}}=W_\theta+B_{\theta'} A_{\theta'},\qquad
 \operatorname{rank}(B_{\theta'} A_{\theta'})\leq r .
 \label{eq:lora}
\end{equation}
Each variational update of $W_\theta$ thus enters the proposal directly.
In an ablation against an independent sampler of the same depth and width, the shared proposal uses $69.7\%$ fewer proposal-specific parameters and achieves comparable training energies (Fig.~S3 in~\cite{SM}).

\begin{figure}[!t]
\centering
\includegraphics[width=\columnwidth]{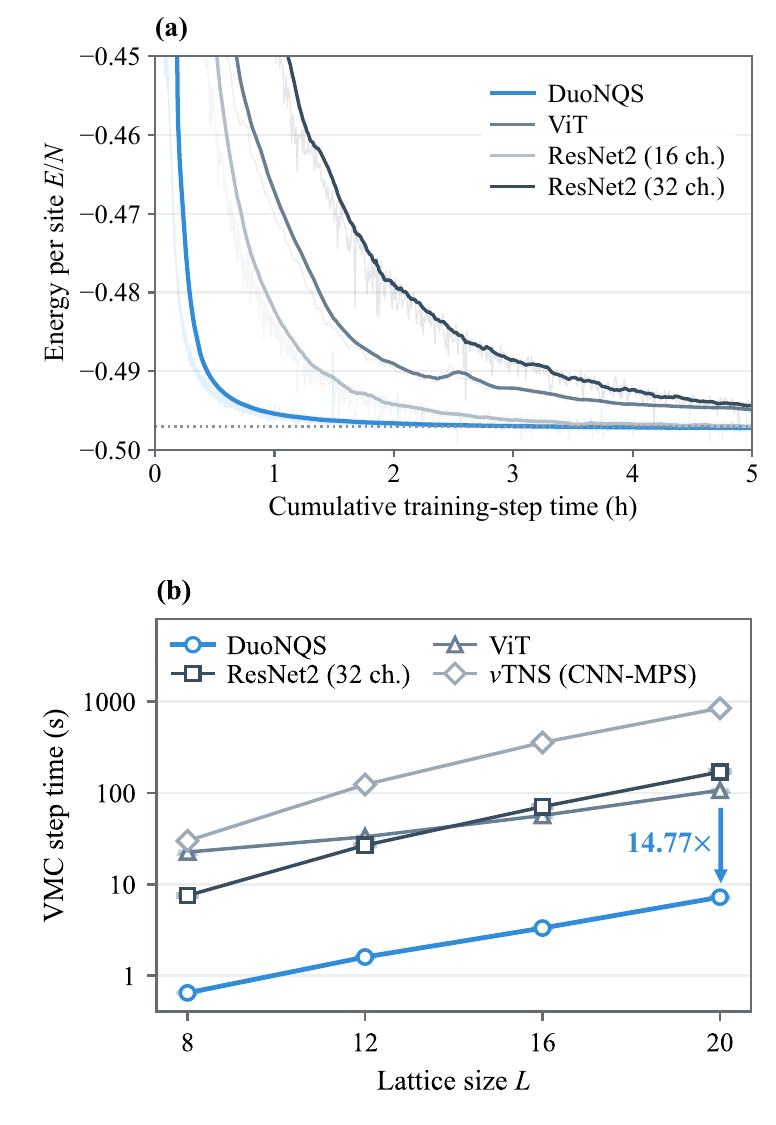}
\caption{\label{fig:scaling}DuoNQS achieves faster energy convergence and reduces the variational Monte Carlo step time by up to two orders of magnitude. (a) Training energy per site versus cumulative training-step time on the $10\times10$ lattice (NVIDIA RTX 5090). Faint traces show individual steps, and the dotted line marks $E/N=-0.4970$. The $\nu$TNS curve lies outside the plotted range (Fig.~S2 in~\cite{SM}). (b) Time per complete VMC step on an NVIDIA H100. Open symbols give medians over ten steps for one run per configuration. The blue arrow marks the $14.77\times$ speedup of DuoNQS over ViT at $L=20$.}
\end{figure}

\textit{Importance-weighted VMC.---}
We use importance sampling to connect the two modes for observable estimation and variational optimization.
Given the target and proposal distributions in Eq.~\eqref{eq:born_proposal}, we draw $M$ independent configurations from $q_{\theta'}(s;\theta)$, assign each configuration an importance weight
$w_k=|\Psi_\theta(s_k)|^2/q_{\theta'}(s_k;\theta)$, and normalize weights as $\tilde{w}_k=w_k/\sum_j w_j$.
The energy estimate: 
\begin{equation}
 \begin{aligned}
 \widehat E &= \operatorname{Re}\sum_k \tilde{w}_k E_{\mathrm{loc}}(s_k),\\
 E_{\mathrm{loc}}(s) &= \sum_{s'}H_{ss'}\frac{\Psi_\theta(s')}{\Psi_\theta(s)}.
 \end{aligned}
 \label{eq:energy}
\end{equation}
The same weights give access to spin and bond correlations by replacing $H$ with corresponding operators. 
Self-normalization cancels $Z_\theta$ and yields consistent estimates when $q_{\theta'}$ covers the support of $p_\theta$.
DuoNQS thus retains direct AR sampling by normalizing the proposal conditionals, leaving the variational wavefunction free of a normalization constraint that can limit its flexibility~\cite{Bortone2024}.
To quantify sampling efficiency, we compute the effective sample size (ESS),
\begin{equation}
 \mathrm{ESS}=\frac{1}{\sum_k \tilde{w}_k^2}.
 \label{eq:weights}
\end{equation}
The ratio $\mathrm{ESS}/M$ approaches unity as the proposal distribution converges to the target Born distribution. Table S2 of~\cite{SM} reports this ratio for different lattice sizes.

As in conventional VMC, DuoNQS minimizes the variational energy, with the AR proposal serving solely to facilitate sampling.
The two modes are optimized separately.
In wavefunction mode, we minimize the variational energy by the weighted covariance of the local energy and logarithmic wavefunction derivatives to estimate its gradient. 
In proposal mode, we perform online distillation of the evolving Born distribution by minimizing the forward Kullback-Leibler divergence at fixed $\theta$ [Eqs.~\eqref{eq:distillation},~\eqref{eq:distillation-gradient} in End Matter].
In adaptive runs, the ratio $\mathrm{ESS}/M$ guides proposal updates before drawing a fresh batch to estimate the energy gradient (Algorithm~\ref{alg:adaptive-vmc}).

\textit{Scalability and large-system accuracy.---}
To assess the scalability and accuracy of DuoNQS, we consider the spin-$1/2$ $J_1$–$J_2$ Heisenberg model on a periodic $L\times L$ square lattice with $N=L^2$ spins,
\begin{equation}
 H=J_1\sum_{\langle ij\rangle}\mathbf S_i\cdot\mathbf S_j
   +J_2\sum_{\langle\!\langle ij\rangle\!\rangle}\mathbf S_i\cdot\mathbf S_j.
 \label{eq:hamiltonian}
\end{equation}
Here, $J_1$ and $J_2$ denote nearest- and next-nearest-neighbor exchange couplings, respectively. We set $J_1=1$ and $J_2=0.5$ and work in the $S^z_{\mathrm{tot}}=0$ sector~\cite{Choo2019,Rende2024Linear}.

We first compare the time required by different methods to reach a given variational energy. Figure~\ref{fig:scaling}(a) shows the convergence of DuoNQS, ViT~\cite{Rende2024Linear}, ResNet2~\cite{Chen2024}, and $\nu$TNS (CNN-MPS)~\cite{Fan2026} on the $10\times10$ lattice without explicit symmetry projection.
Unless otherwise specified, all simulations are performed on a single NVIDIA GeForce RTX 5090 GPU (32 GB).
The trailing $600\,\mathrm{s}$ average of the energy per site first reaches $-0.4970$ after $3.10\,\mathrm{h}$ of cumulative training time for DuoNQS and after $4.94\,\mathrm{h}$ for the 16-channel ResNet2. The ViT and 32-channel ResNet2 averages remain above this threshold throughout the $5\,\mathrm{h}$ shown, while $\nu$TNS energy remains above $-0.45$. After further optimization with symmetry projection, DuoNQS achieves a final variational energy per site of $-0.49762(3)$.

We next quantify how the computational cost of a complete VMC step scales with system size [Fig.~\ref{fig:scaling}(b)]. 
To accommodate the memory requirements of all methods, we perform these benchmarks on a single NVIDIA H100 GPU without explicit symmetry projection.
As $L$ increases from 8 to 20, the median step time of DuoNQS grows from $0.65$ to $7.24\,\mathrm{s}$. At $L=20$, the corresponding times for ViT~\cite{Viteritti2026}, ResNet2, and $\nu$TNS are $107$, $170$, and $846\,\mathrm{s}$, respectively, with DuoNQS having 15- to 117-fold speedups. Figure S1 in~\cite{SM} provides the wall-clock time per VMC step separately for sampling, local energy evaluation, and parameter updates.

Beyond its computational efficiency, DuoNQS achieves high variational accuracy even on large lattices (Table~\ref{tab:energies}).
Specifically, we obtain $E/N = -0.49674(3)$ at $L=16$ and $E/N = -0.49654(3)$ at $L=20$, placing the DuoNQS energies within $0.06\%$ of the lowest variational energy reported.
At $L=20$, DuoNQS runs VMC steps $117$ times faster than $\nu$TNS, the lowest-energy reference [Fig.~\ref{fig:scaling}(b)].
This speedup leaves more room to improve variational accuracy within the same compute budget.
For the benchmarks in Fig.~\ref{fig:scaling}, we take the reference methods' hyperparameters from the original publications or the authors' public implementations, as detailed in~\cite{SM}.
We next estimate physical characteristics by DuoNQS.

\textit{Competing orders and finite-size scaling.---}
At $J_2/J_1=0.5$, distinguishing a quantum spin liquid from weak magnetic or valence-bond order requires careful finite-size analysis~\cite{Hu2013,Gong2014,Nomura2021,Liu2022,Qian2024}. 
We evaluate the squared order parameters on lattices of linear sizes $L=6,8,10,16,20$,
\begin{equation}
 m_\gamma^2(\mathbf q)=\frac{1}{N^2}\sum_{i,j}
 e^{i\mathbf q\cdot(\mathbf r_i-\mathbf r_j)}C_\gamma(i,j),
 \label{eq:order_parameters}
\end{equation}
where $\gamma\in\{s,d,p\}$ labels spin, dimer, and plaquette correlations. We define $C_s(i,j)=\langle\mathbf S_i\cdot\mathbf S_j\rangle$, while $C_d(i,j)$ and $C_p(i,j)$ are the connected correlators of $\mathcal D_i=\mathbf S_i\cdot\mathbf S_{i+\hat x}$ and $\mathcal P_i=(R_i+R_i^{-1})/2$, respectively.
Here $R_i$ cyclically permutes the four spins around plaquette $i$. We evaluate $m_s^2$ at $(\pi,\pi)$ and $m_d^2$ at $(\pi,0)$. For $m_p^2$, we average over the $C_4$-equivalent momenta $(\pi,0)$ and $(0,\pi)$ to reduce statistical noise.

\begin{figure}[!tbp]
\centering
\includegraphics[width=1.0\columnwidth]{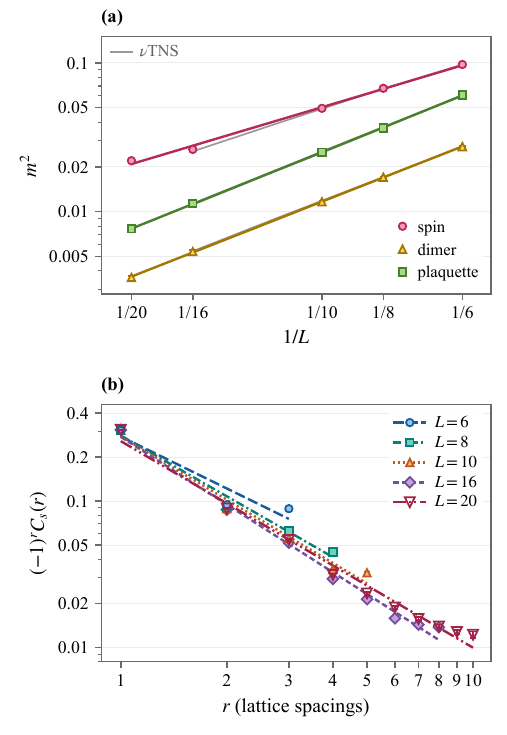}
\caption{\label{fig:orders}DuoNQS reveals suppressed magnetic and valence-bond order and signatures of algebraic spin correlations consistent with a gapless spin liquid at $J_2/J_1=0.5$. (a) Squared order parameters versus $1/L$. Gray curves show $\nu$TNS (CNN-MPS) results~\cite{Fan2026}. (b) Staggered spin correlations averaged over $\pm\hat x$ and $\pm\hat y$ for $1\leq r\leq L/2$. Dashed lines show unweighted linear fits in log-log coordinates. Error bars denote one jackknife standard error.}
\end{figure}

Across $L$ from $6$ to $20$, all three squared order parameters decrease systematically [Fig.~\ref{fig:orders}(a)], matching the $\nu$TNS benchmarks of Fan et al.~\cite{Fan2026} at the four overlapping sizes $L=6,8,10$, and $16$.
The squared dimer and plaquette order parameters drop more steeply than the squared staggered magnetization, so the present data provide no evidence for long-range N\'eel or valence-bond order within the accessible system sizes.

To probe the low-energy properties, we further examine the spatial decay of staggered spin correlations.
For short-range Hamiltonians with a unique gapped ground state, connected correlations of local observables decay exponentially at large distances~\cite{HastingsKoma2006,NachtergaeleSims2006}. In Fig.~\ref{fig:orders}(b), the staggered spin correlations obtained by DuoNQS nearly coincide at short distances across all lattice sizes.
At $L=16, 20$, the staggered spin correlations exhibit approximately linear behavior on a log-log plot over intermediate distances, suggesting algebraic decay. %
Taken together, the results support%
a gapless quantum spin liquid at $J_2/J_1=0.5$.
Further investigations on larger lattices are needed to rule out weak long-range order or a crossover to exponential decay at longer distances.

\textit{Discussion.---}
Our results demonstrate that the many-body correlations learned by a variational wave function can also guide the efficient sequential generation of configurations. By sharing these correlations, DuoNQS allows the wave function and the autoregressive sampler to be optimized for their respective tasks. This flexibility enables high variational accuracy and efficient ancestral sampling within a single neural network. 
For the frustrated square-lattice $J_1$-$J_2$ Heisenberg model at $J_2/J_1=0.5$, DuoNQS achieves variational energies within $0.06\%$ of the CNN-MPS benchmarks on $16\times16$ and $20\times20$ lattices using a single GPU. This combination of accuracy and scalability facilitates the investigation of competing quantum phases through finite-size scaling.

Another advantage of DuoNQS is its flexibility in the choice of variational wave function. Recent advances enhanced the expressive power of NQS by incorporating physical structures such as fermionic determinants~\cite{Doschl2026}, string-bond states~\cite{Shen2026}, and resonating valence bonds~\cite{ViterittiRVB2026} into neural wave functions. These developments are complementary to DuoNQS, as the resulting wave functions can be incorporated into its wavefunction mode while retaining autoregressive proposal generation. 
In particular, DuoNQS could accommodate hybrid architectures such as CNN-MPS~\cite{Fan2026} while benefiting from recent advances in GPU-accelerated tensor-network contractions~\cite{Chen2026}.
Such extensions could further improve variational accuracy while preserving efficient ancestral sampling. DuoNQS thus paves the way for future neural quantum state designs that benefit from advances in both wave function representation and autoregressive generation.

\begin{acknowledgments}
\textit{Acknowledgments}---
This work was supported by the National Natural Science Foundation of China (No.~12575035, No.~12322501, No.~12325501, No.~T2225018, No.~12188101, and No.~T2121001),
the Strategic Priority Research Program of the Chinese Academy of Sciences (No.~XDB1680000),
the Cross-Disciplinary Key Project of Beijing Natural Science Foundation (No.~Z250005), and the Natural Science Foundation of Sichuan Province  (No.~2026NSFSCZY0124). 
A PyTorch code of the algorithm is openly available on GitHub [to be inserted upon acceptance].
\end{acknowledgments}
\bibliography{DuoNQS}

@article{Carleo2017,
  author = {Carleo, Giuseppe and Troyer, Matthias},
  title = {Solving the quantum many-body problem with artificial neural networks},
  journal = {Science},
  volume = {355},
  pages = {602--606},
  year = {2017},
  doi = {10.1126/science.aag2302}
}

@article{Choo2019,
  author = {Choo, Kenny and Neupert, Titus and Carleo, Giuseppe},
  title = {Two-dimensional frustrated {$J_1$--$J_2$} model studied with neural network quantum states},
  journal = {Phys. Rev. B},
  volume = {100},
  pages = {125124},
  year = {2019},
  doi = {10.1103/PhysRevB.100.125124}
}

@article{Sharir2020,
  author = {Sharir, Or and Levine, Yoav and Wies, Noam and Carleo, Giuseppe and Shashua, Amnon},
  title = {Deep Autoregressive Models for the Efficient Variational Simulation of Many-Body Quantum Systems},
  journal = {Phys. Rev. Lett.},
  volume = {124},
  pages = {020503},
  year = {2020},
  doi = {10.1103/PhysRevLett.124.020503}
}

@article{HibatAllah2020,
  author = {Hibat-Allah, Mohamed and Ganahl, Martin and Hayward, Lauren E. and Melko, Roger G. and Carrasquilla, Juan},
  title = {Recurrent neural network wave functions},
  journal = {Phys. Rev. Research},
  volume = {2},
  pages = {023358},
  year = {2020},
  doi = {10.1103/PhysRevResearch.2.023358}
}

@article{Viteritti2023,
  author = {Viteritti, Luciano Loris and Rende, Riccardo and Becca, Federico},
  title = {Transformer Variational Wave Functions for Frustrated Quantum Spin Systems},
  journal = {Phys. Rev. Lett.},
  volume = {130},
  pages = {236401},
  year = {2023},
  doi = {10.1103/PhysRevLett.130.236401}
}

@article{Chen2024,
  author = {Chen, Ao and Heyl, Markus},
  title = {Empowering deep neural quantum states through efficient optimization},
  journal = {Nat. Phys.},
  volume = {20},
  pages = {1476--1481},
  year = {2024},
  doi = {10.1038/s41567-024-02566-1}
}

@article{Li2022,
  author = {Li, M. and Chen, J. and Xiao, Q. and Wang, F. and Jiang, Q. and Zhao, X. and Lin, R. and An, H. and Liang, X. and He, L.},
  title = {Bridging the Gap Between Deep Learning and Frustrated Quantum Spin System for Extreme-Scale Simulations on New Generation of {Sunway} Supercomputer},
  journal = {IEEE Trans. Parallel Distrib. Syst.},
  volume = {33},
  pages = {2846--2859},
  year = {2022},
  doi = {10.1109/TPDS.2022.3145163}
}

@article{Liang2023,
  author = {Liang, X. and Li, M. and Xiao, Q. and Chen, J. and Yang, C. and An, H. and He, L.},
  title = {Deep learning representations for quantum many-body systems on heterogeneous hardware},
  journal = {Mach. Learn.: Sci. Technol.},
  volume = {4},
  pages = {015035},
  year = {2023},
  doi = {10.1088/2632-2153/acc56a}
}

@misc{Viteritti2026,
  author = {Viteritti, Luciano Loris and Rende, Riccardo and Sachdev, Subir and Carleo, Giuseppe},
  title = {Approaching the Thermodynamic Limit with Neural-Network Quantum States},
  year = {2026},
  eprint = {2602.02665},
  archivePrefix = {arXiv},
  primaryClass = {cond-mat.str-el},
  doi = {10.48550/arXiv.2602.02665}
}

@misc{Fan2026,
  author = {Fan, Chaohui and Zhan, Bo and Gu, Yuntian and Liu, Tong and Wu, Yantao and Qin, Mingpu and Lv, Dingshun and Xiang, Tao},
  title = {Disentangling Tensor Network States with Deep Neural Network},
  year = {2026},
  eprint = {2603.14425},
  archivePrefix = {arXiv},
  primaryClass = {cond-mat.str-el},
  doi = {10.48550/arXiv.2603.14425}
}

@article{Ledinauskas2025,
  author = {Ledinauskas, Eimantas and Anisimovas, Egidijus},
  title = {Neural importance resampling: a practical sampling strategy for neural quantum states},
  journal = {Mach. Learn.: Sci. Technol.},
  volume = {7},
  pages = {015020},
  year = {2026},
  doi = {10.1088/2632-2153/ae37c9}
}

@inproceedings{Hu2022,
  author = {Hu, Edward J. and Shen, Yelong and Wallis, Phillip and Allen-Zhu, Zeyuan and Li, Yuanzhi and Wang, Shean and Wang, Lu and Chen, Weizhu},
  title = {{LoRA}: Low-Rank Adaptation of Large Language Models},
  booktitle = {Proceedings of the International Conference on Learning Representations},
  year = {2022},
  url = {https://openreview.net/forum?id=nZeVKeeFYf9}
}

@article{Bagrov2021,
  author = {Bagrov, Andrey A. and Iliasov, Askar A. and Westerhout, Tom},
  title = {Kinetic samplers for neural quantum states},
  journal = {Phys. Rev. B},
  volume = {104},
  pages = {104407},
  year = {2021},
  doi = {10.1103/physrevb.104.104407}
}

@article{Bortone2024,
  author = {Bortone, Massimo and Rath, Yannic and Booth, George H.},
  title = {Impact of conditional modelling for a universal autoregressive quantum state},
  journal = {Quantum},
  volume = {8},
  pages = {1245},
  year = {2024},
  doi = {10.22331/q-2024-02-08-1245}
}

@article{ChenConv2025,
  author = {Chen, Ao and Naik, Vighnesh Dattatraya and Heyl, Markus},
  title = {Convolutional transformer wave functions},
  journal = {Phys. Rev. Research},
  volume = {8},
  pages = {L022040},
  year = {2026},
  doi = {10.1103/7xwp-25y9}
}

@article{Choo2018Symmetries,
  author = {Choo, Kenny and Carleo, Giuseppe and Regnault, Nicolas and Neupert, Titus},
  title = {Symmetries and Many-Body Excitations with Neural-Network Quantum States},
  journal = {Phys. Rev. Lett.},
  volume = {121},
  pages = {167204},
  year = {2018},
  doi = {10.1103/physrevlett.121.167204}
}

@article{Gong2014,
  author = {Gong, Shou-Shu and Zhu, Wei and Sheng, D. N. and Motrunich, Olexei I. and Fisher, Matthew P. A.},
  title = {Plaquette Ordered Phase and Quantum Phase Diagram in the Spin-$1/2$ {$J_1$--$J_2$} Square {Heisenberg} Model},
  journal = {Phys. Rev. Lett.},
  volume = {113},
  pages = {027201},
  year = {2014},
  doi = {10.1103/physrevlett.113.027201}
}

@misc{HibatAllahSymm2022,
  author = {Hibat-Allah, Mohamed and Melko, Roger G. and Carrasquilla, Juan},
  title = {Supplementing Recurrent Neural Network Wave Functions with Symmetry and Annealing to Improve Accuracy},
  booktitle = {Fourth Workshop on Machine Learning and the Physical Sciences (NeurIPS)},
  year = {2021},
  url = {https://ml4physicalsciences.github.io/2021/files/NeurIPS_ML4PS_2021_92.pdf}
}

@article{Hu2013,
  author = {Hu, Wen-Jun and Becca, Federico and Parola, Alberto and Sorella, Sandro},
  title = {Direct evidence for a gapless {$Z_2$} spin liquid by frustrating {N{\'e}el} antiferromagnetism},
  journal = {Phys. Rev. B},
  volume = {88},
  pages = {060402},
  year = {2013},
  doi = {10.1103/physrevb.88.060402}
}

@article{Lange2024,
  author = {Lange, Hannah and Van de Walle, Anka and Abedinnia, Atiye and Bohrdt, Annabelle},
  title = {From architectures to applications: a review of neural quantum states},
  journal = {Quantum Sci. Technol.},
  volume = {9},
  pages = {040501},
  year = {2024},
  doi = {10.1088/2058-9565/ad7168}
}

@article{Liu2022,
  author = {Liu, Wen-Yuan and Gong, Shou-Shu and Li, Yu-Bin and Poilblanc, Didier and Chen, Wei-Qiang and Gu, Zheng-Cheng},
  title = {Gapless quantum spin liquid and global phase diagram of the spin-$1/2$ {$J_1$--$J_2$} square antiferromagnetic {Heisenberg} model},
  journal = {Sci. Bull.},
  volume = {67},
  pages = {1034--1041},
  year = {2022},
  doi = {10.1016/j.scib.2022.03.010}
}

@article{Luo2023,
  author = {Luo, Di and Chen, Zhuo and Hu, Kaiwen and Zhao, Zhizhen and Hur, Vera Mikyoung and Clark, Bryan K.},
  title = {Gauge-invariant and anyonic-symmetric autoregressive neural network for quantum lattice models},
  journal = {Phys. Rev. Research},
  volume = {5},
  pages = {013216},
  year = {2023},
  doi = {10.1103/physrevresearch.5.013216}
}

@misc{Malyshev2023,
  author = {Malyshev, Aleksei and Arrazola, Juan Miguel and Lvovsky, A. I.},
  title = {Autoregressive Neural Quantum States with Quantum Number Symmetries},
  year = {2023},
  eprint = {2310.04166},
  archivePrefix = {arXiv},
  doi = {10.48550/arXiv.2310.04166},
  primaryClass = {quant-ph}
}

@article{Moss2025,
  author = {Moss, M. Schuyler and Wiersema, Roeland and Hibat-Allah, Mohamed and Carrasquilla, Juan and Melko, Roger G.},
  title = {Leveraging recurrence in neural network wavefunctions for large-scale simulations of {Heisenberg} antiferromagnets on the square lattice},
  journal = {Phys. Rev. B},
  volume = {112},
  pages = {134450},
  year = {2025},
  doi = {10.1103/6ccd-wzhz}
}

@misc{Nicoli2019,
  author = {Nicoli, Kim and Kessel, Pan and Strodthoff, Nils and Samek, Wojciech and M{\"{u}}ller, Klaus-Robert and Nakajima, Shinichi},
  title = {Comment on ``{Solving} statistical mechanics using {VANs}'':
         {Introducing} {saVANt} -- {VANs} enhanced by importance
         and {MCMC} sampling},
  year = {2019},
  eprint = {1903.11048},
  archivePrefix = {arXiv},
  doi = {10.48550/arXiv.1903.11048},
  primaryClass = {cond-mat.stat-mech}
}

@article{Nomura2021,
  author = {Nomura, Yusuke and Imada, Masatoshi},
  title = {{Dirac}-Type Nodal Spin Liquid Revealed by Refined Quantum Many-Body Solver Using Neural-Network Wave Function, Correlation Ratio, and Level Spectroscopy},
  journal = {Phys. Rev. X},
  volume = {11},
  pages = {031034},
  year = {2021},
  doi = {10.1103/PhysRevX.11.031034}
}

@article{Qian2024,
  author = {Qian, Xiangjian and Qin, Mingpu},
  title = {Absence of spin liquid phase in the {$J_1$--$J_2$} {Heisenberg} model on the square lattice},
  journal = {Phys. Rev. B},
  volume = {109},
  pages = {L161103},
  year = {2024},
  doi = {10.1103/physrevb.109.l161103}
}

@article{Reh2023,
  author = {Reh, Moritz and Schmitt, Markus and G{\"{a}}rttner, Martin},
  title = {Optimizing design choices for neural quantum states},
  journal = {Phys. Rev. B},
  volume = {107},
  pages = {195115},
  year = {2023},
  doi = {10.1103/physrevb.107.195115}
}

@article{Rende2024Linear,
  author = {Rende, Riccardo and Viteritti, Luciano Loris and Bardone, Lorenzo and Becca, Federico and Goldt, Sebastian},
  title = {A simple linear algebra identity to optimize large-scale neural network quantum states},
  journal = {Commun. Phys.},
  volume = {7},
  pages = {260},
  year = {2024},
  doi = {10.1038/s42005-024-01732-4}
}

@article{Roth2023,
  author = {Roth, Christopher and Szab{\'{o}}, Attila and MacDonald, Allan H.},
  title = {High-accuracy variational {Monte Carlo} for frustrated magnets with deep neural networks},
  journal = {Phys. Rev. B},
  volume = {108},
  pages = {054410},
  year = {2023},
  doi = {10.1103/physrevb.108.054410}
}

@article{Wu2019VAN,
  author = {Wu, Dian and Wang, Lei and Zhang, Pan},
  title = {Solving Statistical Mechanics Using Variational Autoregressive Networks},
  journal = {Phys. Rev. Lett.},
  volume = {122},
  pages = {080602},
  year = {2019},
  doi = {10.1103/physrevlett.122.080602}
}

@article{HastingsKoma2006,
  author = {Hastings, Matthew B. and Koma, Tohru},
  title = {Spectral Gap and Exponential Decay of Correlations},
  journal = {Commun. Math. Phys.},
  volume = {265}, pages = {781--804}, year = {2006},
  doi = {10.1007/s00220-006-0030-4}
}

@article{NachtergaeleSims2006,
  author = {Nachtergaele, Bruno and Sims, Robert},
  title = {{Lieb-Robinson} Bounds and the Exponential Clustering Theorem},
  journal = {Commun. Math. Phys.},
  volume = {265}, pages = {119--130}, year = {2006},
  doi = {10.1007/s00220-006-1556-1}
}

@article{Liang2021Hybrid,
  author = {Liang, Xiao and Dong, Shao-Jun and He, Lixin},
  title = {Hybrid convolutional neural network and projected entangled pair states wave functions for quantum many-particle states},
  journal = {Phys. Rev. B}, volume = {103}, pages = {035138}, year = {2021},
  doi = {10.1103/PhysRevB.103.035138}
}

@article{Wang2024Amplitude,
  author = {Wang, Jia-Qi and Wu, Han-Qing and He, Rong-Qiang and Lu, Zhong-Yi},
  title = {Variational optimization of the amplitude of neural-network quantum many-body ground states},
  journal = {Phys. Rev. B}, volume = {109}, pages = {245120}, year = {2024},
  doi = {10.1103/PhysRevB.109.245120}
}

@article{Ferrari2019,
  author = {Ferrari, Francesco and Becca, Federico and Carrasquilla, Juan},
  title = {Neural {Gutzwiller}-projected variational wave functions},
  journal = {Phys. Rev. B}, volume = {100}, pages = {125131}, year = {2019},
  doi = {10.1103/PhysRevB.100.125131}
}

@inproceedings{Chen2022Lanczos,
  author = {Chen, Hongwei and Hendry, Douglas and Weinberg, Phillip and Feiguin, Adrian},
  title = {Systematic improvement of neural network quantum states using {Lanczos}},
  booktitle = {Advances in Neural Information Processing Systems},
  volume = {35}, year = {2022},
  doi = {10.52202/068431-0544}
}

@inproceedings{Oord2016PixelRNN,
  author = {van den Oord, A{\"a}ron and Kalchbrenner, Nal and Kavukcuoglu, Koray},
  title = {Pixel Recurrent Neural Networks},
  booktitle = {Proceedings of the 33rd International Conference on Machine Learning},
  series = {Proceedings of Machine Learning Research},
  volume = {48},
  pages = {1747--1756},
  publisher = {PMLR},
  year = {2016},
  url = {https://proceedings.mlr.press/v48/oord16.html}
}

@inproceedings{Brown2020GPT3,
  author = {Brown, Tom and Mann, Benjamin and Ryder, Nick
    and Subbiah, Melanie and Kaplan, Jared D.
    and Dhariwal, Prafulla and Neelakantan, Arvind
    and Shyam, Pranav and Sastry, Girish
    and Askell, Amanda and others},
  title = {Language Models are Few-Shot Learners},
  booktitle = {Advances in Neural Information Processing Systems},
  volume = {33},
  pages = {1877--1901},
  year = {2020},
  url = {https://proceedings.neurips.cc/paper/2020/hash/1457c0d6bfcb4967418bfb8ac142f64a-Abstract.html}
}

@article{Humeniuk2023,
  title = {Autoregressive neural {Slater-Jastrow} ansatz for variational {Monte Carlo} simulation},
  author = {Humeniuk, Stephan and Wan, Yuan and Wang, Lei},
  journal = {SciPost Phys.},
  volume = {14},
  pages = {171},
  year = {2023},
  doi = {10.21468/SciPostPhys.14.6.171}
}

@article{Sharma2026,
  title = {Comparing symmetrized determinant neural quantum states for the {Hubbard} model},
  author = {Sharma, Louis and Shokry, Ahmedeo and Nutakki, Rajah and Simard, Olivier and Ferrero, Michel and Vicentini, Filippo},
  journal = {Phys. Rev. B},
  volume = {113},
  pages = {245104},
  year = {2026},
  publisher = {American Physical Society},
  doi = {10.1103/s3kd-bc4q}
}

@article{Gu2026,
  title = {{Pareto} Frontier of Neural Quantum States: Scalable, Affordable, and Accurate Convolutional Backflow for Strongly Correlated Lattice Fermions},
  author = {Gu, Yuntian and Han, Zeyao and Li, Wenrui and Xiao, Zhiyu and Xiang, Tao and Qin, Mingpu and Wang, Liwei and Lv, Dingshun},
  journal = {PRX Intelligence},
  volume = {1},
  number = {2},
  pages = {023001},
  year = {2026},
  publisher = {American Physical Society},
  doi = {10.1103/2kq2-5g5q}
}

@misc{Doschl2026,
  title         = {Gutzwiller Projected Fermionic Neural Quantum States for Quantum Spin Liquid candidates},
  author        = {Fabian D{\"o}schl and Francesco Conoscenti and Hannah Lange and Juan Carrasquilla and Ashvin Vishwanath and Clemens Kuhlenkamp and Annabelle Bohrdt},
  year          = {2026},
  eprint        = {2612.26948},
  archivePrefix = {arXiv},
  primaryClass  = {cond-mat.str-el},
  doi           = {10.48550/arXiv.2612.26948}
}

@misc{Shen2026,
  title         = {Beyond Bond Dimension: Neural Backflow String-Bond States for Chiral Topological Order},
  author        = {Haojie Shen and Rui Wang},
  year          = {2026},
  eprint        = {2612.20421},
  archivePrefix = {arXiv},
  primaryClass  = {cond-mat.str-el},
  doi           = {10.48550/arXiv.2612.20421}
}

@misc{ViterittiRVB2026,
  title         = {Neural-Network Backflow Resonating Valence Bond States for Frustrated Quantum Spin Systems},
  author        = {Luciano Loris Viteritti and Alessandro Sinibaldi and Riccardo Rende},
  year          = {2026},
  eprint        = {2612.20042},
  archivePrefix = {arXiv},
  primaryClass  = {cond-mat.str-el},
  doi           = {10.48550/arXiv.2612.20042}
}

@footnote{SM,
  note = {See Supplemental Material at
  [URL will be inserted by publisher]
  for details of the network architecture and training
  protocol, timing benchmarks, and an analysis of
  parameter savings from backbone sharing.}
}

@inproceedings{FastNQS2027,
  author    = {Duan, Wenli and Zhong, Lu and Liu, Jing and Zhang, Pan and Tang, Ying},
  title     = {Scalable Neural Quantum States with Modern Language Modeling},
  booktitle = {Proceedings of the International Conference on Learning Representations},
  year      = {2027},
  note      = {(to be published)},
  url       = {https://openreview.net/forum?id=Ck2rJAZTDl}
}

@misc{Chen2026,
  author        = {Chen, Jia-Lin and Hu, Jiahang and Yu, Jiajun
                   and Xiang, Tao and Wu, Yantao},
  title         = {{GPU} Infrastructure for Variational Monte Carlo
                   of Tensor Network States},
  year          = {2026},
  eprint        = {2612.36677},
  archivePrefix = {arXiv},
  primaryClass  = {cond-mat.str-el}
}

@article{Wu2024Benchmarks,
  author = {Wu, Dian and Rossi, Riccardo and Vicentini, Filippo
    and Astrakhantsev, Nikita and Becca, Federico and Cao, Xiaodong
    and Carrasquilla, Juan and Ferrari, Francesco and Georges, Antoine
    and Hibat-Allah, Mohamed and others},
  title = {Variational benchmarks for quantum many-body problems},
  journal = {Science},
  volume = {386},
  pages = {296--301},
  year = {2024},
  doi = {10.1126/science.adg9774}
}

@misc{Rende2026Scaling,
  author = {Rende, Riccardo and Sinibaldi, Alessandro and Viteritti, Luciano Loris
    and Wiersema, Roeland and Georges, Antoine and Carleo, Giuseppe},
  title = {Scaling Laws for Neural-Network Quantum States},
  year = {2026},
  eprint = {2606.02794},
  archivePrefix = {arXiv},
  primaryClass = {cond-mat.dis-nn}
}

@inproceedings{Hoffmann2022Chinchilla,
  author = {Hoffmann, Jordan and Borgeaud, Sebastian and Mensch, Arthur
    and Buchatskaya, Elena and Cai, Trevor and Rutherford, Eliza
    and de Las Casas, Diego and Hendricks, Lisa Anne and Welbl, Johannes
    and Clark, Aidan and others},
  title = {An empirical analysis of compute-optimal
           large language model training},
  booktitle = {Advances in Neural Information Processing Systems},
  volume = {35},
  pages = {30016--30030},
  year = {2022},
  doi = {10.52202/068431-2176},
  url = {https://proceedings.neurips.cc/paper_files/paper/2022/file/c1e2faff6f588870935f114ebe04a3e5-Paper-Conference.pdf},
}

\onecolumngrid
\section*{End Matter}
\twocolumngrid

\begin{duotable}
\caption{\label{tab:energies}
Variational energy per site in units
of $J_1$ on periodic $L\times L$ lattices
at $J_2/J_1=0.5$. Parentheses denote
uncertainties in the last digits where available.}
\begin{ruledtabular}
\begin{tabular}{clcl}
$L$ & Method & $E/N$ & Source \\
\hline
10 & CNN & $-0.49516(1)$ & \cite{Choo2019} \\
   & PEPS+CNN & $-0.495502(1)$ & \cite{Liang2021Hybrid} \\
   & DMRG & $-0.495530$ & \cite{Gong2014} \\
   & aCNN & $-0.495627(6)$ & \cite{Wang2024Amplitude} \\
   & RBM & $-0.49575(3)$ & \cite{Ferrari2019} \\
   & CNN & $-0.49586(4)$ & \cite{Reh2023} \\
   & RBM & $-0.4968(4)$ & \cite{Chen2022Lanczos} \\
   & CNN & $-0.49717$ & \cite{Li2022} \\
   & GCNN & $-0.497437(7)$ & \cite{Roth2023} \\
   & CNN & $-0.49747$ & \cite{Liang2023} \\
   & VMC & $-0.49755(1)$ & \cite{Hu2013} \\
   & DuoNQS & $-0.49762(3)$ & Ours \\
   & RBM+PP & $-0.497629(1)$ & \cite{Nomura2021} \\
   & ViT & $-0.497634(1)$ & \cite{Rende2024Linear} \\
   & CTWF & $-0.4976764(7)$ & \cite{ChenConv2025} \\
   & ResNet2 & $-0.4976921(4)$ & \cite{Chen2024} \\
   & $\nu$TNS (CNN-MPS) & $-0.4976939(2)$ & \cite{Fan2026} \\
\hline
16 & CNN & $-0.49626$ & \cite{Li2022} \\
   & CNN & $-0.49659$ & \cite{Liang2023} \\
   & ResNet2 & $-0.4967163(8)$ & \cite{Chen2024} \\
   & DuoNQS & $-0.49674(3)$ & Ours \\
   & $\nu$TNS (CNN-MPS) & $-0.4969140(5)$ & \cite{Fan2026} \\
\hline
20 & DuoNQS & $-0.49654(3)$ & Ours \\
   & ViT & $-0.496732(1)$ & \cite{Viteritti2026} \\
   & $\nu$TNS (CNN-MPS) & $-0.4967987(6)$ & \cite{Fan2026} \\
\end{tabular}
\end{ruledtabular}
\end{duotable}

\begin{duotable}
\caption{\label{tab:step-times}
Stage times in seconds (s) are means over
ten VMC training steps on a single NVIDIA H100 GPU.
Relative cost is the mean time per complete VMC
step divided by the corresponding mean for
DuoNQS at the same $L$.}
\setlength{\tabcolsep}{2pt}
\begin{ruledtabular}
\begin{tabular}{clrrrr}
  & & & Local & & Relative \\
$L$ & Method & Sampling & energy & Update & cost \\
\hline
16 & ResNet2 & 32.11 & 35.30 & 3.337 & $21.2\times$ \\
   & $\nu$TNS & 186.91 & 168.31 & 1.641 & $107.2\times$ \\
   & \textbf{DuoNQS} & \textbf{1.22} & \textbf{2.07} & \textbf{0.035} & $\mathbf{1}\times$ \\
\hline
20 & ViT & 26.70 & 53.47 & 26.797 & $14.8\times$ \\
   & $\nu$TNS & 421.74 & 421.30 & 2.362 & $116.6\times$ \\
   & \textbf{DuoNQS} & \textbf{1.88} & \textbf{5.32} & \textbf{0.050} & $\mathbf{1}\times$ \\
\end{tabular}
\end{ruledtabular}
\end{duotable}

\textit{Computational cost and accuracy.---}
The variational energies of DuoNQS differ from the lowest values in Table~\ref{tab:energies} by $0.035\%$ and $0.052\%$ on the $16\times16$ and $20\times20$ lattices, respectively.
On average, a complete VMC step with DuoNQS takes less than $1\%$ of the time required by $\nu$TNS (CNN-MPS) on both lattices (Table~\ref{tab:step-times}).
For lattices up to $16\times16$, the spin, dimer, and plaquette order parameters obtained with DuoNQS exhibit finite-size trends similar to those reported for $\nu$TNS [Fig.~\ref{fig:orders}(a)].

\begin{figure}[!tbp]
\centering
\includegraphics[width=0.95\columnwidth]{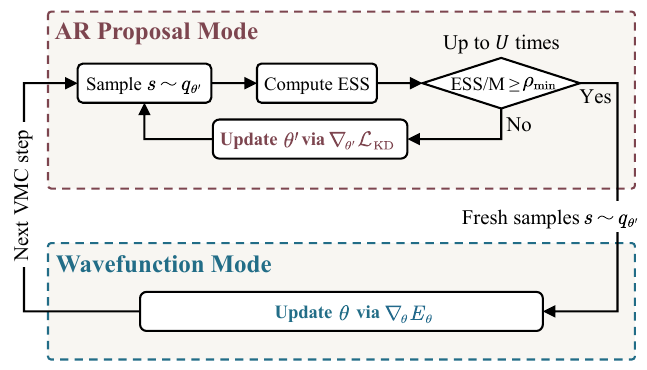}
\caption{\label{fig:training-loops}
Adaptive training procedure of DuoNQS.
The inner loop (burgundy) updates $\theta'$ through online
distillation until $\mathrm{ESS}/M\geq\rho_{\min}$ or the
maximum number of updates $U$ is reached.
The outer loop (blue) updates $\theta$ using fresh configurations
drawn from the adapted AR proposal.}
\end{figure}

\textit{Online distillation of the Born distribution.---}
The AR proposal (student) learns the evolving Born distribution $p_\theta(s)=|\Psi_\theta(s)|^2/Z_\theta$ of the wavefunction mode (teacher).
The teacher evaluates amplitudes on complete configurations drawn by the student, without computing conditional probabilities for individual patches.

\begin{duoalgorithm}{One adaptive VMC step in DuoNQS}
\label{alg:adaptive-vmc}%
\noindent\textbf{Input:} $\theta,{\theta'},M,U,\rho_{\min}$
\par\smallskip\noindent
\renewcommand{\arraystretch}{1.16}%
\begin{tabular}{@{}r@{\quad}l@{}}
1 & \textbf{for} $u=1,\ldots,U$ \textbf{do}\\
2 & \quad Draw $s_1,\ldots,s_M\sim q_{{\theta'}}$ at fixed $\theta$.\\
3 & \quad $\tilde w_k\gets w(s_k)/\sum_j w(s_j)$\\
4 & \quad Update ${\theta'}$ with gradient $-\sum_k\tilde w_k\,g_{\theta'}(s_k)$.\\
5 & \quad Evaluate $\mathrm{ESS}/M$ on a fresh batch.\\
6 & \quad \textbf{if} $\mathrm{ESS}/M\geq\rho_{\min}$ \textbf{then break}\\
7 & \textbf{end for}\\[2pt]
8 & Draw $s_1,\ldots,s_M\sim q_{\theta'}$ and recompute $\tilde w_k$.\\
9 & Evaluate $E_{\rm loc}(s_k)$ and update $\theta$ using the\\
   & weighted energy gradient.
\end{tabular}
\end{duoalgorithm}

At fixed $\theta$, we minimize the forward Kullback-Leibler divergence
\begin{align}
 \mathcal L_{\rm KD}=D_{\rm KL}(p_\theta\Vert q_{\theta'})
 =\sum_s p_\theta(s)\log\frac{p_\theta(s)}{q_{\theta'}(s;\theta)} .
 \label{eq:distillation}
\end{align}
Writing $g_{\theta'}(s)=\nabla_{\theta'}\log q_{\theta'}(s;\theta)$ and differentiating at fixed $p_\theta$ gives
 \begin{align}
\nabla_{\theta'}\mathcal L_{\rm KD}
 &=-\mathbb E_{p_\theta}[g_{\theta'}(s)]\notag\\
 &=-\sum_s q_{\theta'}(s;\theta)
 \frac{p_\theta(s)}{q_{\theta'}(s;\theta)}g_{\theta'}(s)\notag\\
 &=-\mathbb E_{q_{\theta'}}\!\left[
 \frac{p_\theta(s)}{q_{\theta'}(s;\theta)}g_{\theta'}(s)\right]\notag\\
 &=-\frac{\mathbb E_{q_{\theta'}}[w(s)g_{\theta'}(s)]}
 {\mathbb E_{q_{\theta'}}[w(s)]}\notag\\
 &\simeq-\sum_{k=1}^M\tilde w_k g_{\theta'}(s_k),
\label{eq:distillation-gradient}
 \end{align}
where $p_\theta(s)/q_{\theta'}(s;\theta)=w(s)/Z_\theta$
with $w(s)=|\Psi_\theta(s)|^2/q_{\theta'}(s;\theta)$
and $Z_\theta=\mathbb E_{q_{\theta'}}[w]$.
The fit gives greater weight to configurations for which $q_{\theta'}$ underestimates $p_\theta$.
Each energy update changes the target Born distribution and simultaneously updates the proposal through the shared backbone [Eq.~\eqref{eq:lora}].

The resulting training procedure consists of two nested loops, as illustrated in Fig.~\ref{fig:training-loops}.
In the inner loop, we adapt the AR proposal parameters $\theta'$ at fixed $\theta$ using Eq.~\eqref{eq:distillation-gradient}, with the effective sample size (ESS) determining the number of updates, up to a maximum of $U$.
Even in the strongly frustrated regime, the AR proposal typically retains a high ESS fraction; on larger lattices, the potential drop in effective sample efficiency can be compensated by raising $M$ without increasing the number of inner loops $U$.
In the outer loop, we update $\theta$ at fixed $\theta'$ using the importance-weighted energy gradient. 
In the experiments, similar choices of hyperparameters such as $M$, $U$, and $\rho_{\min}$ yield good performance across the lattice sizes under study, with little system-specific tuning.

\end{document}


\title{\textit{Supplemental Material for} Dual-branch Neural Quantum States}

\author{Wenli Duan}
\thanks{These authors contributed equally to this work.}
\affiliation{Institute of Fundamental and Frontier Sciences, University of Electronic Science and Technology of China, Chengdu 611731, China}

\author{Lu Zhong}
\thanks{These authors contributed equally to this work.}
\affiliation{Institute of Fundamental and Frontier Sciences, University of Electronic Science and Technology of China, Chengdu 611731, China}

\author{Lei Wang}
\email[Contact author: ]{wanglei@iphy.ac.cn}
\affiliation{Beijing National Laboratory for Condensed Matter Physics and Institute of Physics, Chinese Academy of Sciences, Beijing 100190, China}

\author{Pan Zhang}
\email[Contact author: ]{panzhang@itp.ac.cn}
\affiliation{Institute of Theoretical Physics, Chinese Academy of Sciences, Beijing 100190, China}
\affiliation{School of Fundamental Physics and Mathematical Sciences, Hangzhou Institute for Advanced Study, UCAS, Hangzhou 310024, China}

\author{Ying Tang}
\email[Contact author: ]{jamestang23@gmail.com}
\affiliation{Institute of Fundamental and Frontier Sciences, University of Electronic Science and Technology of China, Chengdu 611731, China}
\affiliation{School of Physics, University of Electronic Science and Technology of China, Chengdu 611731, China}
\affiliation{Key Laboratory of Quantum Physics and Photonic Quantum Information, Ministry of Education, University of Electronic Science and Technology of China, Chengdu 611731, China}
\affiliation{Non-classical Information Science Basic Discipline Research Center of Sichuan Province, University of Electronic Science and Technology of China, Chengdu 611731, China}

\maketitle
\thispagestyle{empty}
\tableofcontents
\clearpage
\setlength{\intextsep}{9pt plus 2pt minus 2pt}

\section{Network Architecture and Training Protocol}
\label{sec:network}

\subsection{Wavefunction architecture}
\label{sec:wavefunction}
We embed each nonoverlapping $2\times2$ patch by an affine map of its four spins. In each transformer block, spatial attention~\cite{Viteritti2026} combines the value vectors $\mathbf v_j^{(h)}$ of head $h$ according to
\begin{equation}
 \mathbf y_i^{(h)}=\sum_j \alpha^{(h)}_{\mathbf r_j-\mathbf r_i}\,
                 f_h(i,j)\,\mathbf v_j^{(h)},\qquad
 f_h(i,j)=\frac{\exp(-\gamma_h d_{ij})}{\sum_k\exp(-\gamma_h d_{ik})}.
 \label{eq:spatial}
\end{equation}
Here $d_{ij}$ is the shortest Euclidean distance on the periodic grid in units of the grid spacing. Each head learns a range parameter $\gamma_h$, and a signed coupling $J^{(h)}$ for each displacement. A linear map combines the head outputs. The feed-forward layer expands the embedding dimension by a factor of four, applies a GELU activation, and projects back to the original dimension.

For the variational energies at $L=6,8,10$, all six blocks act on the original grid. At $L=16,20$, we merge neighboring patches after two blocks. We concatenate the vectors in each $2\times2$ group and project them onto one vector per $4\times4$ region of spins. We apply layer normalization to the sum of the final vectors over the grid. Two affine maps, each followed by layer normalization, yield the real vectors $\mathbf a$ and $\mathbf b$ that enter the complex log amplitude,
\begin{equation}
 \log\psi_\theta(s)=\sum_\mu\log\cosh(a_\mu+i b_\mu).
 \label{eq:readout}
\end{equation}
We use the Marshall sign convention, implemented by reversing the sign of the off-diagonal exchange matrix elements on nearest-neighbor bonds.

\subsection{Autoregressive proposal}
\label{sec:proposal}
On a single grid we visit the $N_p$ patches in row-major order. A learned start vector precedes the embeddings of $P_1,\ldots,P_{N_p-1}$. At position $i$ the proposal predicts $P_i$ with the spatial coupling
\begin{equation}
 K_{ij}^{(h)}=M_{ij}
 \left[\alpha^{(h)}_{\mathbf r_j-\mathbf r_i}+
       \Delta \alpha^{(h)}_{\mathbf r_j-\mathbf r_i}\right]f_h(i,j),\qquad
 M_{ij}=\begin{cases}1,&j<i,\\0,&j\geq i.\end{cases}
 \label{eq:causal}
\end{equation}
Although $P_j$ enters the sequence at position $j+1$, its displacement from $P_i$ is still $\mathbf r_j-\mathbf r_i$. We normalize $f_h$ over the full grid before masking and learn separate couplings for the start vector. The probability head returns $q_{\theta'}(P_i\mid P_{<i};\theta)$.

The proposal learns $\Delta J^{(h)}$ to adjust the contributions of the available neighbors at fixed $\gamma_h$. Low-rank adapters (LoRA)~\cite{Hu2022} modify the patch embedding and, in each shared block, the value and output maps of attention and both feed-forward matrices. The single-scale proposal shares all six blocks. The multiscale proposal shares the embedding, the patch merger, and the two coarse blocks.

\subsection{Optimization and training hyperparameters}
\label{sec:training}
For adaptive proposal training~\cite{Ledinauskas2025}, we set $U=10$, $\rho_{\min}=0.30$, and $M=6\,000$ in Algorithm~1 of the End Matter.
For the wavefunction update, we estimate the energy gradient on a fresh batch as
\begin{equation}
 \widehat{\nabla_\theta E}
 =2\operatorname{Re}\sum_k\tilde w_k(E_k-\bar E)
 \nabla_\theta\log\Psi_\theta^*(s_k),\qquad
 E_k=E_{\mathrm{loc}}(s_k),\quad \bar E=\sum_k\tilde w_k E_k .
 \label{eq:energy-gradient}
\end{equation}

We use Muon (momentum $0.95$) for matrices and AdamW for other parameters. Table~\ref{tab:neo-settings} lists the peak learning rates for the wavefunction and the fixed rates for the proposal. The wavefunction learning rates decay to $10^{-5}$ on a cosine schedule. We then fine-tune DuoNQS for $5\,000$ steps at each lattice size, enforcing the same symmetries in both the wavefunction and the AR proposal. The imposed symmetries include lattice translations, $C_{4v}$ point-group symmetry, and $\mathbb{Z}_2$ spin-inversion symmetry.

\begin{table}[!htbp]
\caption{\label{tab:neo-settings}Network architecture and first-stage training settings. For $L=16,20$, the proposal shares both coarse-grid blocks with the wavefunction. A dash indicates unshared blocks. Proposal learning rates (LRs) are fixed. Backward passes use FP32 for all lattice sizes.}
\centering
\begin{minipage}{0.9\columnwidth}
\renewcommand{\arraystretch}{1.16}
\newcommand{\settingcol}[1]{\makebox[0.17\linewidth]{#1}}
\begin{ruledtabular}
\begin{tabular}{lccc}
Architecture & Single scale ($L=6,8,10$) & \multicolumn{2}{c}{Multiscale ($L=16,20$)} \\
Grid (spins per token) & \settingcol{$2\times2$} & \settingcol{Fine ($2\times2$)} & \settingcol{Coarse ($4\times4$)} \\
\hline
Transformer blocks & 6 & 2 & 2 \\
Embedding dimension & 60 & 60 & 128 \\
Attention heads per block & 10 & 10 & 16 \\
LoRA rank in shared blocks & 8 & --- & 24 \\[3pt]
\hline
Lattice size $L$ & $6,8,10$ & $16$ & $20$ \\
\hline
Forward precision & TF32 & BF16 & BF16 \\
Total step budget & $15\,000$ & $20\,000$ & $15\,000$ \\
Batch size $M$ (fitting and energy) & $6\,000$ & $6\,000$ & $6\,000$ \\
AR updates per variational step & 1--10 & 1--10 & 1--10 \\
Wavefunction peak LR (Muon) & $0.0015$ & $0.006$ & $0.006$ \\
Wavefunction peak LR (AdamW) & $0.001$ & $0.001$ & $0.001$ \\
Proposal LR (Muon) & $0.0075$ & $0.0075$ & $0.0075$ \\
Proposal LR (AdamW) & $0.001$ & $0.001$ & $0.001$ \\
\end{tabular}
\end{ruledtabular}
\end{minipage}
\end{table}

Across every $L$, each proposal update uses $6\,000$ configurations while the $S^z_{\mathrm{tot}}=0$ sector expands exponentially with the number of spins.
This choice is conservative relative to our scaling benchmarks at $L=16$ and $20$, which use $16\,384$ parallel Markov chains for ViT~\cite{Viteritti2026} and $10\,000$ for ResNet2~\cite{Chen2024}.
Although enlarging the per update sample count with $L$ could further sharpen agreement with the Born distribution and preserve $\mathrm{ESS}/M$ at larger sizes, the present budget already supports reliable convergence.
Table~\ref{tab:energy_ess} reports the resulting DuoNQS energies evaluated on $M=10\,000$ fresh configurations at each lattice size, with the standard error per site remaining below $3.5\times10^{-5}J_1$ across all five lattice sizes.

\begin{table}[!htbp]
\caption{\label{tab:energy_ess}DuoNQS energy per site, its standard error (SE), and effective sample size at $J_2/J_1=0.5$.}
\centering
\begin{minipage}{0.9\columnwidth}
\begin{ruledtabular}
\begin{tabular}{ccccc}
$L$ & $E/N$ ($J_1$) & $\mathrm{SE}(E/N)$ ($10^{-5}J_1$) & $\mathrm{ESS}$ & $\mathrm{ESS}/M$ (\%) \\
\hline
 6 & $-0.503787$ & $2.4$ & $9\,518$ & $95.18$ \\
 8 & $-0.498927$ & $2.3$ & $9\,124$ & $91.24$ \\
10 & $-0.497619$ & $2.7$ & $8\,287$ & $82.87$ \\
16 & $-0.496738$ & $3.2$ & $5\,397$ & $53.97$ \\
20 & $-0.496538$ & $3.4$ & $3\,211$ & $32.11$ \\
\end{tabular}
\end{ruledtabular}
\end{minipage}
\end{table}

\section{Computational Efficiency}
\label{sec:efficiency}
\subsection{Timing protocol}

For the convergence comparison at $L=10$ in Fig.~2(a) of the main text,
we adopt the network architectures and training hyperparameters of
the reference methods from their original publications or the authors'
public implementations.
For the scaling benchmarks in Fig.~2(b), we use the settings reported
for the largest lattice studied with each method ($L=16$ or $20$)
and keep them fixed across $L=8,12,16,20$.

In Fig.~2(a), each solid curve shows the average energy per site
over the preceding $600\,\mathrm{s}$ of training, starting with
the first full window.
Figure~\ref{fig:nutns-convergence} shows the full energy range for $\nu$TNS.

\begin{figure}[!htbp]
\centering
\includegraphics[width=0.95\linewidth]{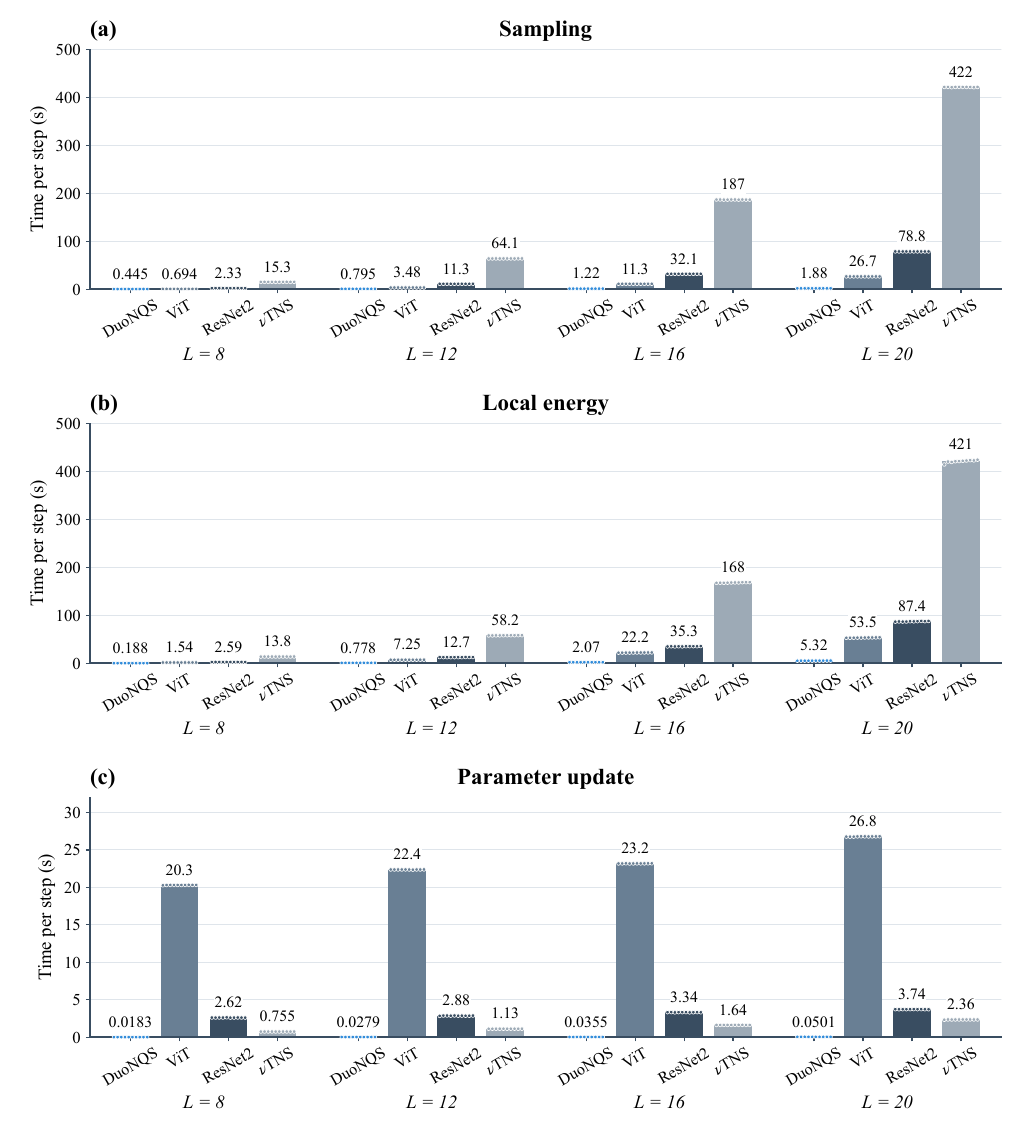}
\caption{\label{fig:efficiency}Wall-clock time per VMC step on an NVIDIA H100 GPU for (a) sampling, (b) local energy evaluation, and (c) parameter updates on $L\times L$ lattices.
Each bar and its numerical label give the mean over ten steps following ten warmup steps in a single run. Dots show the individual measurements.
Bar colors follow Fig.~2(b) of the main text.}
\end{figure}

\begin{figure}[!htbp]
\centering
\includegraphics[width=5.3in]{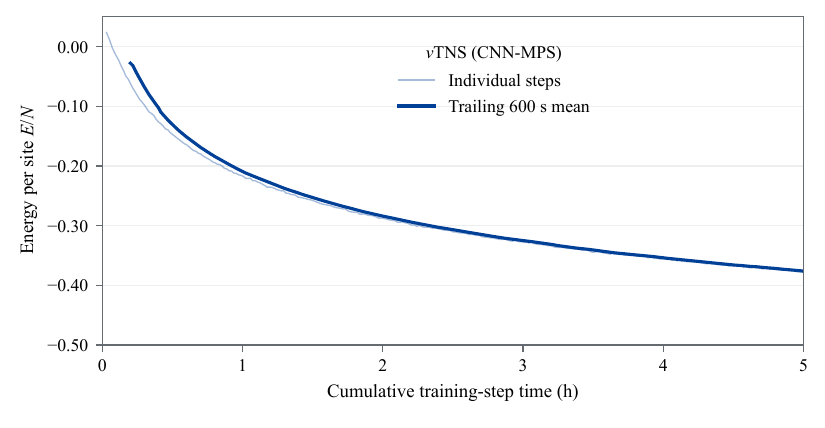}
\caption{\label{fig:nutns-convergence}Training energy per site for $\nu$TNS (CNN-MPS, $D=20$) on the periodic $10\times10$ lattice at $J_2/J_1=0.5$ without explicit symmetry projection.
The light and dark curves show individual estimates and their trailing $600\,\mathrm{s}$ average.
Within the $5\,\mathrm{h}$ shown, $\nu$TNS completed 294 steps.}
\end{figure}

For each method and lattice size on the H100, we time ten consecutive variational Monte Carlo (VMC) steps after ten warmup steps.
We synchronize the GPU at each stage boundary and exclude initialization and file I/O.
Figure~2(b) reports the median step time, and Fig.~\ref{fig:efficiency} reports the mean time for each stage over the same ten steps.
For DuoNQS, sampling includes ten proposal updates, sampling diagnostics, configuration generation, and importance weighting.

\clearpage

\subsection{Parameter settings for the reference methods}
\label{sec:reference-settings}
We denote the number of spins by $N=L^2$ and report sample counts per VMC step.

\medskip
\noindent\textit{ViT.}
Both models have eight layers, embedding dimension 72, and 12 heads per layer.
For Fig.~2(a), we reproduce the first training stage of Rende \textit{et al.}~\cite{Rende2024Linear} without explicit symmetry projection.
As in the authors' \href{https://huggingface.co/nqs-models/j1j2_square_10x10_05}{plain ViT on Hugging Face}, factored attention preserves translation invariance on the grid of $2\times2$ patches.
We implement the $267\,720$-parameter ViT of Ref.~\cite{Rende2024Linear} in Tachys, with 144 hidden units and ReLU activation in each feedforward network.
After 20 warmup sweeps, we use $6\,000$ samples per stochastic reconfiguration step.
The learning rate follows a $10\,000$-step cosine schedule from $0.03$ to $0.0003$.
For Fig.~2(b), we follow Ref.~\cite{Viteritti2026} and use $4\times4$ patches, spatial attention with initial range $\gamma=3$, and SPRING with a fixed learning rate of $0.005$ and the \href{https://github.com/tachys-dev/tachys/blob/3a6d06c8e220c1f3c4b5e51261fd8e6cae6e5aa0/tachys/optimizer/optimizers.py}{Tachys default} momentum of $0.9$.
For these benchmarks, we set \verb|XLA_FLAGS="--xla_gpu_enable_triton_gemm=false"| because Triton GEMM kernels for two FP64 matrix multiplications in spatial attention failed to compile during XLA autotuning.
Both protocols use a diagonal shift of $10^{-4}$ and one sweep of $N$ exchange attempts per chain per step.

\medskip
\noindent\textit{ResNet2.}
We use the two 16-layer networks with $3\times3$ kernels listed as models 1 and 2 in the \href{https://github.com/ChenAo-Phys/MinSR/blob/6b6493f19ec9aa31fdaa73b48b32e5990e170b16/examples/measure.py}{MinSR repository} of Chen and Heyl~\cite{Chen2024}.
At $L=10$ we compare 16 and 32 channels per layer, and on the H100 we use 32 channels.
Both protocols use MinSR with $10\,000$ samples and learning rate $10^{-3}$ from the authors' \href{https://github.com/ChenAo-Phys/MinSR/blob/6b6493f19ec9aa31fdaa73b48b32e5990e170b16/examples/train.py}{training example}.
At $L=10$ we follow the example and sample from a distribution proportional to $|\psi|$, reweighting the energy estimates accordingly.
For the H100 timings we use the \href{https://github.com/ChenAo-Phys/MinSR/blob/6b6493f19ec9aa31fdaa73b48b32e5990e170b16/quantax/sampler/metropolis.py}{sampler default} $|\psi|^2$.
Each chain makes $2N$ exchange attempts per step in both protocols.

\medskip
\noindent\textit{$\nu$TNS (CNN-MPS).}
Following Fan \textit{et al.}~\cite{Fan2026}, we use 20 convolutional layers with 32 channels, two MPS branches, and bond dimension $D=20$ at $L=10$ and $D=15$ for the H100 timings.
For both protocols we use the settings in Ref.~\cite{Fan2026}, with $4\,096$ samples, $2N$ Monte Carlo attempts per chain, and MARCH with $\mu=0.98$, $\beta=0.995$, and damping $10^{-3}$.
At $L=10$ we also adopt the imaginary time step $\tau=0.1$ and initial update norm of $0.15$ listed there, with decay after step $4\,000$.
For the H100 timings we use the authors' \href{https://github.com/bytedance/laqx/blob/43759ac2af4460933e294f24f433a4fb53189273/docs/examples/spin.md}{LaQX spin example} with $\texttt{norm}=0.02$ and the \href{https://github.com/bytedance/laqx/blob/43759ac2af4460933e294f24f433a4fb53189273/laqx/utils/march.py}{MARCH schedule}.

\section{Parameter Savings from Backbone Sharing}
\label{sec:ar-ablation}
\begin{figure}[!htbp]
\centering
\includegraphics[width=\linewidth]{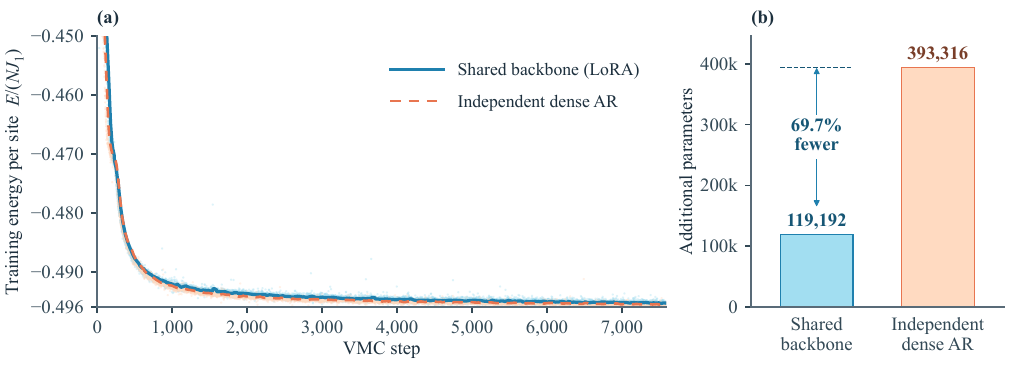}
\caption{\label{fig:ar-ablation}Shared and independent proposals on the $16\times16$ lattice.
(a) Energy per site over $7\,590$ VMC steps for one run per proposal.
(b) Trainable parameters added to the same wavefunction architecture.}
\end{figure}

We compare two proposals of equal depth and width on the periodic $16\times16$ lattice at $J_2/J_1=0.5$ in the $S^z_{\mathrm{tot}}=0$ sector. Both runs use the unprojected wavefunction.
The independent proposal replaces each adapted matrix $W_\theta+B_{\theta'} A_{\theta'}$ with a separately trained dense matrix of the same shape.
Both runs use the same $470\,600$-parameter wavefunction architecture, learning-rate schedule, and batch size of $6\,000$, with up to ten proposal updates per VMC step after initialization.
After the first $1\,000$ steps, the mean energies per site in each subsequent $1\,000$-step window differ by less than $0.1\%$ relative to the independent proposal [Fig.~\ref{fig:ar-ablation}(a)].
We count shared parameters as part of the wavefunction. Sharing reduces the proposal-specific parameter count from $393\,316$ to $119\,192$ ($69.7\%$) and the total count by $31.7\%$ [Fig.~\ref{fig:ar-ablation}(b)].

\section{Computational Efficiency and Scaling Perspectives}
\label{sec:compute-scaling}

\begin{figure}[!htbp]
\centering
\includegraphics[width=4.15in]{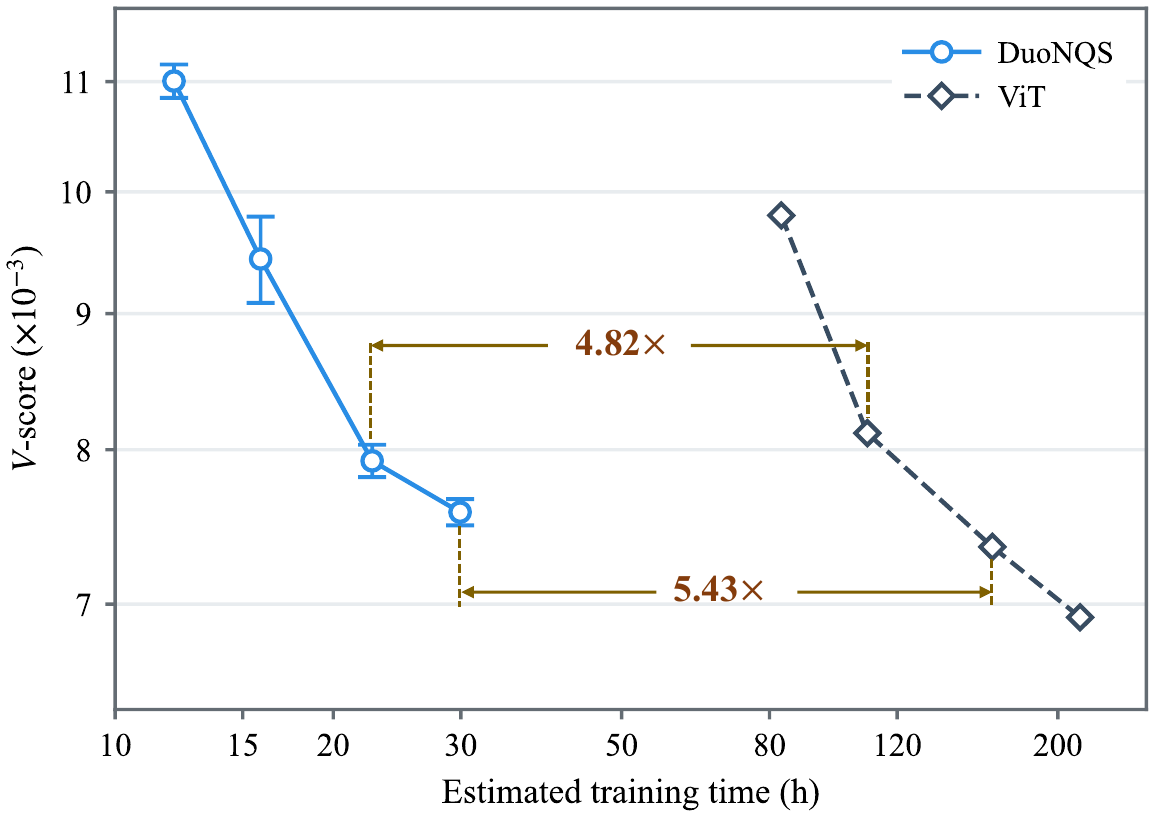}
\caption{\label{fig:vscore-time}Final $V$-score versus estimated training time on one NVIDIA H100 PCIe GPU.
Lines connect separate runs at 6, 8, 12, and 16 layers from left to right.
For DuoNQS we used $10^6$ importance samples per final state. Bars show one approximate sampling standard error and exclude variation across training seeds.
ViT scores are the best of three seeds from Fig.~5 of Ref.~\cite{Rende2026Scaling}. The ViT times are our independent estimates, provided for reference.}
\end{figure}

At comparable final $V$-scores, we estimate that DuoNQS uses about one fifth as many GPU hours as ViT in the two comparisons below (Fig.~\ref{fig:vscore-time}).
We consider the periodic $12\times12$ square lattice at $J_2/J_1=0.5$ and quantify variational accuracy by $V=N\,\mathrm{Var}(H)/\langle H\rangle^2$~\cite{Wu2024Benchmarks,Rende2026Scaling}.
Even at equal depth, the two methods differ in wavefunction parameter count and Monte Carlo batch size $M$.
We therefore pair runs by their final $V$-scores under each method's training protocol.

At approximately $0.45$ million wavefunction parameters, DuoNQS (12 layers) achieves a $2.37\%$ lower $V$-score than ViT (8 layers) at an estimated cost of $22.6$ versus $109.2$ GPU hours.
At approximately $0.6$ million wavefunction parameters, DuoNQS (16 layers) achieves a $3.05\%$ higher $V$-score than ViT (12 layers) at an estimated cost of $29.9$ versus $162.4$ GPU hours.

\noindent\textit{Benchmark protocol.}
For DuoNQS we varied the depth while retaining the $L=10$ single-scale settings in Table~\ref{tab:neo-settings} ($M=6\,000$). We used the first training stage without symmetry projection.
For ViT we digitized the $M=16\,384$ series in Fig.~5 of Ref.~\cite{Rende2026Scaling}.
Each additional block adds the same forward cost at fixed width and patch size. We therefore inferred the ViT depths from the positions of the points along the compute axis, taking the first and last points to correspond to 2 and 20 layers.

On one H100 PCIe GPU, we timed ten complete VMC steps after five warmup steps. We extrapolated the mean step time to $S=15\,000$ steps for DuoNQS and $S=10\,000$ for ViT.
For ViT we used an embedding dimension of 72 and the MARCH optimizer following Ref.~\cite{Rende2026Scaling}. We benchmarked each inferred depth in Tachys with $4\times4$ patches, FP64 arithmetic, and one MCMC sweep per step.
The actual ViT training times in Ref.~\cite{Rende2026Scaling} may differ owing to hardware and implementation choices.

\smallskip
\noindent\textit{Towards compute-optimal scaling.}
The reduced computational cost of DuoNQS enables a broader exploration of NQS scaling laws under finite computational budgets.
Rende \textit{et al.}~\cite{Rende2026Scaling} studied $V$-score scaling with $f=C_{\mathrm{fwd}}MS$, where $C_{\mathrm{fwd}}$ is the forward evaluation cost in FLOPs per configuration.
By combining autoregressive importance sampling with first-order optimization, DuoNQS offers a promising setting for extending such studies to the full cost of VMC training, including sampling, local energy evaluation, backpropagation, and parameter updates.

\enlargethispage{3pt}
Reallocating the computational savings of DuoNQS to improve variational accuracy remains an open challenge.
Increasing the network depth from 8 to 16 layers at fixed width, $M$, and $S$ nearly doubled $f$ while reducing the $V$-score by $19.7\%$.
Whether increasing $M$ or $S$ instead would yield greater gains at the same computational cost remains an open question.
Inspired by compute-optimal scaling in language models~\cite{Hoffmann2022Chinchilla}, it would be interesting to determine how the optimal allocation of computational resources among model capacity, sampling, and optimization evolves with the total GPU-hour budget.

\bibliography{DuoNQS}